%% file: main.tex
\documentclass[journal]{IEEEtran}
\usepackage[cmex10]{amsmath}
\usepackage{amssymb}
\usepackage{graphicx}
\usepackage{booktabs}
\usepackage{multirow}
\usepackage{algorithm}
\usepackage{algpseudocode}
\usepackage{pifont}
\usepackage[hidelinks]{hyperref}
\usepackage{cite}
\newcommand{\cmark}{\ding{51}}
\newcommand{\xmark}{\ding{55}}
\newcommand{\nr}{n.r.}

\newcommand{\KL}{\mathrm{KL}}
\newtheorem{proposition}{Proposition}
\begin{document}

\title{Privacy-Preserving Multi-Agent Reinforcement Learning for Fair Peer-to-Peer Energy Trading in Community Microgrids}

\author{Moslem~Uddin,~\IEEEmembership{Member,~IEEE,}
	Huadong~Mo,~\IEEEmembership{Member,~IEEE,}
	and~Daoyi~Dong,~\IEEEmembership{Fellow,~IEEE}%
	
	\thanks{Moslem Uddin is with the School of Engineering 
		Technology, The University of New South Wales, Canberra, 
		ACT 2610, Australia (e-mail: moslem.uddin.bd@gmail.com).}
	
	\thanks{Huadong Mo is with the School of Systems and 
		Computing, The University of New South Wales, Canberra, 
		ACT 2610, Australia (e-mail: huadong.mo@unsw.edu.au).}
	
	\thanks{Daoyi Dong is with the Australian AI Institute, 
		Faculty of Engineering and Information Technology, 
		University of Technology Sydney, Sydney, NSW 2007, 
		Australia (e-mail: Daoyi.Dong@uts.edu.au).}
	
\thanks{Corresponding authors: Moslem Uddin, Huadong Mo, 
	and Daoyi Dong.}
}

\markboth{ }%
{Uddin \MakeLowercase{\textit{et al.}}: 
	Privacy-Preserving MARL for Fair P2P Energy Trading}

\maketitle

\begin{abstract}
The objective of this study is to train peer-to-peer (P2P) trading agents for a community microgrid with a formal privacy guarantee for household data and a fairness term in the reward. The proposed method, DPF-MAPPO, pretrains a shared multi-agent policy on public household data. It then fine-tunes the policy on the participants' data with clipped, noised and securely aggregated updates, a Kolm--Pollak fairness reward and a KL anchor to the pretrained policy. A R\'enyi accountant gives an $(\varepsilon,\delta)$ guarantee for each household-day, and a proof shows that a reward based on Jain's index pays above-average savers to save less. Tests used Ausgrid household data, 2026--27 New South Wales tariffs and two IEEE European low-voltage feeders. For 20 participants over a test year, DPF-MAPPO at $\varepsilon=4$ cut bills by $16.1\pm1.0\%$, against $12.4\%$ for multi-agent proximal policy optimisation and $14.8\%$ for its independent variant ($p\le0.02$). No household paid more than without trading. Utility was unchanged for $\varepsilon$ from 1 to 8, and a membership-inference attack stayed at chance level. Savings rose to $20.5\%$ at 100 participants without voltage violations. Public pretraining carried most of the benefit, and private fine-tuning kept it at no measurable cost.
\end{abstract}


\section*{Nomenclature}
\addcontentsline{toc}{section}{Nomenclature}
\begin{IEEEdescription}[\IEEEusemathlabelsep\IEEEsetlabelwidth{$\pi^{\mathrm{imp}}_t,\pi^{\mathrm{exp}}$}]
\item[$i,\,t,\,d$] Household, half-hour interval, day.
\item[$N,\,H$] Number of participants; households on the feeders (110).
\item[$L_{i,t},\,G_{i,t}$] Load and available PV energy (kWh).
\item[$e_{i,t},\,\bar E,\,\bar P$] Battery state of charge; capacity; power limit.
\item[$x_{i,t}$] Net position after curtailment (kWh, $>0$ buyer).
\item[$\rho_{i,t},\,q_{i,t}$] Order price and quantity.
\item[$p^*_t,\,m_{i,t}$] Clearing price; matched volume.
\item[$\pi^{\mathrm{imp}}_t,\pi^{\mathrm{exp}}$] Import tariff; export feed-in tariff.
\item[$C_{i,d},\,B_{i,d}$] Daily cost; daily saving against no trading.
\item[$\bar D$] Public saving normaliser (\$5.186/day).
\item[$\lambda_F,\,\beta$] Fairness weight; Kolm--Pollak curvature.
\item[$\mu$] Weight of the KL anchor.
\item[$q,\,C,\,\sigma,\,z$] Sampling rate; clipping norm; noise multiplier; effective multiplier per round.
\item[$\varepsilon,\,\delta$] Differential privacy parameters.
\item[$\kappa$] Fraction of colluding noise shares.
\end{IEEEdescription}

\section{Introduction}

\IEEEPARstart{R}{ooftop} photovoltaic (PV) systems and home batteries have turned many residential customers into prosumers, and P2P trading lets them sell surplus energy to neighbours at a price between the retail tariff and the feed-in tariff \cite{tushar2020overview}.Multi-agent reinforcement learning (MARL) has gained increasing 
attention for coordinating prosumer bidding and battery dispatch 
under uncertainties in electricity demand, PV generation, and 
electricity prices \cite{ye2021scalable,qiu2021ijcai,qiu2023meanfield}. Two concerns have received much less attention. Learning agents are trained on household load and PV records, which reveal occupancy and daily routines. In addition, a market that lowers the average bill can still leave some households worse off than before.

Research on these two issues in learned P2P trading is still in its infancy. In \cite{qiu2021ijcai} and \cite{qiu2023meanfield}, the critic used public auction information or a mean-field term in place of other agents' observations. Ye \textit{et al.} \cite{ye2025frl} trained agents with federated averaging of model parameters, and Liu \textit{et al.} \cite{liu2025beafl} combined federated learning with a blockchain. These designs keep raw data local. 
Despite preserving data locality, these approaches do not report
formal $(\varepsilon,\delta)$-DP guarantees, leaving potential
privacy vulnerabilities associated with information leakage from 
model updates \cite{zhu2019dlg}.
Formal differential privacy (DP) has been applied to P2P markets solved by optimisation or game theory. Cao \textit{et al.} \cite{cao2026dp} proved $\varepsilon$-DP for Nash-equilibrium seeking and tested an inference attack, and DP was added to reported market data in \cite{ahmed2024dp}. Liu \textit{et al.} \cite{liu2024hybrid} kept the exact optimum with homomorphic encryption and secret sharing. These approaches, however, do not address privacy-preserving 
policy learning in P2P energy markets.

Fairness has mostly been handled in the market design. Energy collectives with fairness indices \cite{moret2019collectives}, Nash bargaining over profit allocation \cite{zhong2021nash} and fairness-indexed ADMM markets \cite{zare2024fair} are examples. Dynge and Cali \cite{dynge2025justice} showed that common indicators can rate clearly unequal outcomes as fair, so the metric inside an objective has to be justified and checked against others. In learning-based markets, fairness has entered the reward through scores produced by a large language model \cite{jadhav2026fairmarket,ma2026equity}. Network limits are a third requirement. Samende \textit{et al.} \cite{samende2022maddpg} used network tariffs set by the distribution system operator (DSO), and Liu \textit{et al.} \cite{liu2025carbon} trained agents on an unbalanced feeder. Table~\ref{tab:lit} summarises the gap. 
The integration of formal DP guarantees, closed-form fairness 
objectives, and distribution network constraints into learning-based 
P2P energy trading, together with empirical validation of privacy 
protection against inference attacks, remains unexplored.

\begin{table}[!t]
\caption{Comparison with representative studies}
\label{tab:lit}
\centering\footnotesize
\setlength{\tabcolsep}{3.5pt}
\begin{tabular}{lccccc}
\toprule
Study & Learned & Formal & Fairness in & Network & Privacy \\
 & agents & DP & objective & limits & attack \\
\midrule
\cite{ye2021scalable} & \cmark & \xmark & \xmark & \nr & \xmark \\
\cite{qiu2023meanfield} & \cmark & \xmark & \xmark & \xmark & \xmark \\
\cite{samende2022maddpg} & \cmark & \xmark & \xmark & \cmark & \xmark \\
\cite{liu2025carbon} & \cmark & \xmark & \xmark & \cmark & \xmark \\
\cite{ye2025frl} & \cmark & \xmark & \xmark & \xmark & \xmark \\
\cite{jadhav2026fairmarket} & \cmark & \xmark & LLM score & \nr & \xmark \\
\cite{cao2026dp} & \xmark & \cmark & \xmark & \nr & \cmark \\
\cite{zhong2021nash} & \xmark & \xmark & \cmark & \cmark & \xmark \\
\cite{zare2024fair} & \xmark & \xmark & \cmark & \cmark & \xmark \\
This paper & \cmark & \cmark & \cmark & \cmark & \cmark \\
\bottomrule
\multicolumn{6}{@{}l}{\scriptsize \nr: not reported.}\\
\end{tabular}
\end{table}

Therefore, in this study, a differentially private and fairness-regularised extension of multi-agent proximal policy optimisation (MAPPO) \cite{yu2022mappo}, named DPF-MAPPO, is proposed and tested on Australian data. Each building block is known. The contribution lies in combining them under a stated threat model and in measuring what each part adds. In summary, the importance and the originality of this study are as follows:
\begin{itemize}
\item A training scheme for P2P trading agents in which household updates are clipped, noised with distributed Gaussian noise and securely aggregated, with an $(\varepsilon,\delta)$ guarantee per household-day and an analysis of how the guarantee weakens when peers collude (Section~\ref{sec:method}).
\item A fairness reward based on the Kolm--Pollak welfare function \cite{kolm1976unequal}. It rises with every household's saving and needs no shared statistic. A proof shows that a reward built on Jain's index pays households to save less, and five reward designs are compared (Section~\ref{sec:problem}).
\item A benchmark on Ausgrid household data, 2026--27 tariffs and two IEEE European low-voltage (LV) feeders, with six baselines, two ablations, 10 to 100 participants, three-phase AC checks and a membership-inference attack (Sections~\ref{sec:setup} and \ref{sec:results}).
\item Evidence from a three-seed fine-tuning study that public pretraining provides most of the utility, that unanchored fine-tuning on participants lowers it, and that a KL anchor keeps it at every tested privacy level (Section~\ref{sec:results}).
\end{itemize}

The remainder of this paper is organised as follows. Section~\ref{sec:system} describes the community, the market and the network. Section~\ref{sec:problem} defines the learning problem and the fairness reward. Section~\ref{sec:method} presents DPF-MAPPO and its privacy guarantee. Section~\ref{sec:setup} gives the case study, and Section~\ref{sec:results} reports the results. Section~\ref{sec:conclusion} concludes the paper.

\section{System Model}\label{sec:system}

\subsection{Community and Households}
A day $d$ is one episode of $T=48$ half-hour intervals. The community sits on two copies of the IEEE European LV test feeder \cite{schneider2018feeders}, each with 55 single-phase connection points, so $H=110$ households are connected. 
Among the $H$ households, $N\in\{10,20,50,100\}$ participate 
in P2P energy trading, while the remaining $H-N$ households 
operate under a rule-based battery control strategy and 
exchange energy exclusively with the retailer.

Households are of three types in a 30/40/30 mix: type A has 6.6~kWp of PV and a 13.5~kWh, 5~kW battery \cite{tesla2017powerwall}, type B has PV only, and type C has neither. The state of charge evolves as
\begin{equation}
e_{i,t+1}=e_{i,t}+\eta u^{c}_{i,t}-u^{d}_{i,t}/\eta,\qquad 0\le e_{i,t}\le \bar E,
\end{equation}
where $u^c$ and $u^d$ are the charge and discharge energies and $\eta=\sqrt{0.9}$. Battery actions are projected onto the power and energy limits before execution, so every executed action is feasible. The net position is $x_{i,t}=L_{i,t}-G_{i,t}+u^c_{i,t}-u^d_{i,t}+\zeta_{i,t}$, where $\zeta_{i,t}$ is PV curtailed by the DSO.

\subsection{Market Clearing and Settlement}
The market is a uniform-price $k$-double auction with $k=1/2$, which suits zero-marginal-cost sellers \cite{zhao2023auction}. Each participant submits an order with price $\rho_{i,t}\in[\pi^{\mathrm{exp}},\pi^{\mathrm{imp}}_t]$ and quantity $q_{i,t}\in[0,|x_{i,t}|]$. Bids are sorted in descending price order and asks in ascending order. The cleared volume is the largest volume at which the marginal bid $\hat b$ is at least the marginal ask $\hat a$, and the price is $p^*_t=k\hat b+(1-k)\hat a$. Orders priced exactly at $p^*_t$ are filled pro rata. The interval cost of household $i$ is
\begin{multline}
c_{i,t}=p^*_t\,(m^{b}_{i,t}-m^{s}_{i,t})+\pi^{\mathrm{imp}}_t\,(x^{+}_{i,t}-m^{b}_{i,t})\\
-\pi^{\mathrm{exp}}\,(x^{-}_{i,t}-m^{s}_{i,t})+\phi\,(m^{b}_{i,t}+m^{s}_{i,t})/2,
\label{eq:cost}
\end{multline}
where $m^b$ and $m^s$ are the matched buy and sell volumes, $x^{+}=\max(x,0)$, $x^{-}=\max(-x,0)$ and $\phi$ is a P2P network-use fee. 
Bounding P2P trading prices by the retail and feed-in tariffs 
ensures that participants are no worse off than under 
conventional retailer-based transactions.
The mechanism is anonymous and budget balanced. A mid-market rate (MMR) market \cite{long2017mmr} is used as a second baseline.

\subsection{Network Layer}\label{sec:net}
Loads and inverters are modelled at unity power factor, and the voltage limits are 216--253~V (0.8993--1.0533~pu on a 240.2~V base). During training and evaluation, the voltages within each feeder are approximated as $v\approx v^0+K(x-x^0)$. The sensitivity matrix $K$ was obtained by finite differences of the three-phase AC power flow in pandapower \cite{thurner2018pandapower}. After the agents act, the DSO checks this linear model. If any voltage exceeds the upper limit, it solves a small linear programme that minimises the curtailed energy $\sum_i\zeta_{i,t}$ subject to $v^0+K(x+\zeta-x^0)\le v_{\max}-\nu$, with a 1~V margin $\nu$ and the HiGHS solver \cite{huangfu2018highs}. Curtailed energy is lost export, so the agents see it in their bills. All methods, including no trading, run under the same backstop. Reported network results come from the full three-phase AC power flow on 28 test days, seven per season.

\section{Learning Problem}\label{sec:problem}

\subsection{Partially Observable Markov Game}
Each participant observes its own load, PV, scaled state of charge and asset type, together with public signals: time features, the tariffs, the previous interval's clearing price and volume, the number of active buyers and sellers, a curtailment flag for its feeder and the NSW regional wholesale price. The action $a_{i,t}\in[0,1]^3$ has three parts. The battery set-point is a residual on self-consumption, $u=(G-L)+(2a^{b}-1)\bar P\Delta t$, so $a^b=1/2$ reproduces the rule-based battery. The order price is $\rho=\pi^{\mathrm{exp}}+a^{p}(\pi^{\mathrm{imp}}_t-\pi^{\mathrm{exp}})$, and the offered quantity is $q=a^{q}|x|$. The step reward is $r_{i,t}=-c_{i,t}$ with $\gamma=1$. At the end of the day, a household that leaves its battery emptier than it started pays for the missing energy at the off-peak tariff.

\subsection{Fairness Reward}
The daily saving is $B_{i,d}=C^{\mathrm{base}}_{i,d}-C_{i,d}$, where $C^{\mathrm{base}}_{i,d}$ is the cost of the same household with no P2P trading and the rule-based battery. It is scaled by the public constant $\bar D=\$5.186$/day, the Default Market Offer reference bill for the Ausgrid area \cite{aer2026dmo} divided by 365. The scaled saving $x_{i,d}=B_{i,d}/\bar D$ enters a Kolm--Pollak utility \cite{kolm1976unequal}, which is added to the last step of the day:
\begin{equation}
R^{F}_{i,d}=\lambda_F\,\bar D\,\frac{1-e^{-\beta x_{i,d}}}{\beta}.
\label{eq:kp}
\end{equation}
The utility is increasing and concave, with slope 1 at zero saving and slope $e^{\beta|x|}$ for a loss. A household that loses money therefore receives a stronger learning signal than one that already saves. Since the sum of such utilities is the Kolm--Pollak welfare of the community, the reward follows the same logic as $\alpha$-fair allocation \cite{mo2000fair}.

\subsection{Why Not Jain's Index}
Jain's index $J(s)=\big(\sum_i s_i\big)^2/\big(N\sum_i s_i^2\big)$ \cite{jain1984fairness} is the usual fairness metric in P2P studies, and a natural design is to add its marginal to each reward. The following result shows why this design fails.

\begin{proposition}\label{prop:jain}
Let $s\in\mathbb R^N_{\ge0}$ with $S_1=\sum_i s_i>0$ and $S_2=\sum_i s_i^2$. Then
\begin{equation}
\frac{\partial J}{\partial s_i}=\frac{2S_1}{NS_2}\Big(1-\frac{s_iS_1}{S_2}\Big),
\label{eq:jgrad}
\end{equation}
which is negative if and only if $s_i>S_2/S_1$, and $S_2/S_1\ge S_1/N$. In addition, $J(cs)=J(s)$ for every $c>0$.
\end{proposition}

\textit{Proof:} Eq. (\ref{eq:jgrad}) follows from the quotient rule. The sign condition is read directly from (\ref{eq:jgrad}), and $S_2/S_1\ge S_1/N$ is the Cauchy--Schwarz inequality $NS_2\ge S_1^2$. Scale invariance holds because numerator and denominator are both homogeneous of degree two. \hfill$\square$

Proposition~\ref{prop:jain} has two consequences for learning. Every household that saves more than $S_2/S_1$, a level at or above the mean saving, is rewarded for saving less. 
The scale invariance of $J$ implies that a proportional reduction 
in savings across all households incurs no fairness penalty.
Furthermore, clipping negative savings at zero eliminates the 
fairness incentive for households experiencing financial losses 
to reduce those losses.
In contrast, the marginal of (\ref{eq:kp}) is $\lambda_F e^{-\beta x_{i,d}}>0$ for every household. It is largest for the households with the lowest saving and remains defined for losses. The sum of (\ref{eq:kp}) over households is therefore increasing in every saving, which rules out levelling down by construction.

\begin{figure}[!t]
\centering
\includegraphics[width=\columnwidth]{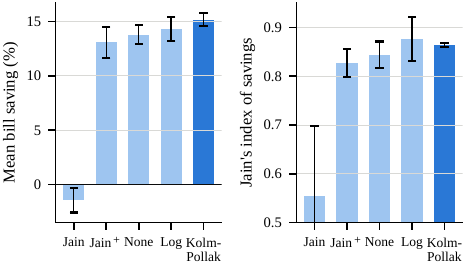}
\caption{Fairness reward designs on the validation year ($N=20$, $\varepsilon=4$, 2 seeds): mean bill saving (left) and Jain's index of savings (right). Jain$^+$: Jain marginal clipped at zero.}
\label{fig:fairdesign}
\end{figure}

This prediction was confirmed in a pilot run with the Jain marginal as reward, in which the community lost 1.6--12.1\% against no trading. Five reward designs were then compared on the validation year (Fig.~\ref{fig:fairdesign}): the Jain marginal; the same marginal clipped at zero; no fairness term; an $\alpha$-fair utility with $\alpha=1$ \cite{mo2000fair}; and the Kolm--Pollak utility. With the plain Jain marginal, the community lost 1.4\% against no trading, and Jain's index fell to 0.55. Clipping the marginal at zero removed the loss, but the saving (13.1\%) stayed below that obtained with no fairness term (13.8\%). The $\alpha$-fair utility saved 14.3\%, and the Kolm--Pollak utility saved 15.2\%, the highest of the five designs, with Jain's indices of 0.876 and 0.864. The Kolm--Pollak term also needs no aggregate statistic, because (\ref{eq:kp}) depends only on the household's own day. Jain's index is kept as an evaluation metric.

\section{DPF-MAPPO}\label{sec:method}

\subsection{Threat Model and Protected Unit}
Three adversaries are considered: an honest-but-curious aggregator, which may also run the market; curious peers, who may collude with each other or with the aggregator; and an external observer of the released model. All parties follow the protocol. The protected unit is one household-day, i.e. the 48-interval load and PV record of household $i$ on day $d$, under add/remove adjacency. The guarantee covers every message a household sends during training and everything computed from those messages, including the released policy. Market orders and clearing results are not covered. They are what any P2P market reveals to its operator, and protecting them would need secure clearing \cite{liu2024hybrid}.

\subsection{Public Pretraining}
All participants share one actor and one critic, each a multilayer perceptron with two hidden layers of 64 units. The actor outputs Beta distributions over the three action parts. Both networks are first trained without noise by standard PPO \cite{schulman2017ppo} on a separate population of 110 households. 
available Ausgrid dataset \cite{ratnam2017ausgrid} and is 
entirely distinct from the households connected to the feeder. 
Only data from the designated training year are used.
Pretraining uses 1,500 rounds of 16 sampled days, four epochs and four minibatches. Since it uses no participant data, it consumes no privacy budget.

\subsection{Private Fine-Tuning}
Fine-tuning runs in $K=300$ rounds (Algorithm~\ref{alg:dpf}). In each round, every training day of every participant joins the batch independently with probability $q=48/365$. The community simulates the sampled days with the current policy. For each sampled day, household $i$ computes the gradient of its PPO loss on that day's 48 transitions. The loss is
\begin{equation}
\ell_{i,d}(\theta)=\ell^{\mathrm{PPO}}_{i,d}(\theta)+\mu\,\frac{1}{T}\sum_{t}\KL\!\big(\pi_{0}(\cdot\,|\,o_{i,t})\,\|\,\pi_{\theta}(\cdot\,|\,o_{i,t})\big),
\label{eq:loss}
\end{equation}
where $\ell^{\mathrm{PPO}}$ is the clipped PPO actor-critic loss with an entropy bonus, $\pi_0$ is the pretrained policy and $\mu=1$. Advantages are normalised within the day, and the baseline cost and $\bar D$ use no other day, so each per-day gradient depends on one record only. The per-day gradient is clipped to norm $C=1$. Household $i$ sums its clipped gradients, adds Gaussian noise with standard deviation $\sigma C/\sqrt N$, and sends the result through secure aggregation \cite{bonawitz2017secagg}. The aggregate therefore carries noise with standard deviation $\sigma C$, and the aggregator sees only the sum. It applies an Adam step and broadcasts the new parameters. This is repeated for $E=2$ epochs per round.

The KL regularisation term in (\ref{eq:loss}) mitigates the 
performance degradation observed during continued PPO training 
on participant data under both private and non-private training 
conditions. The reference policy is derived exclusively from 
public data and incurs no additional privacy expenditure.

\begin{algorithm}[!t]
\caption{DPF-MAPPO fine-tuning}\label{alg:dpf}
\begin{algorithmic}[1]
\Require Pretrained $(\theta_0,\phi_0)$; $K$, $q$, $E$, $C$, $\sigma$, $\mu$
\For{$k=1,\dots,K$}
  \State Each day of each participant joins batch $\mathcal B_k$ w.p. $q$
  \State Simulate the days in $\mathcal B_k$ with $\pi_{\theta_{k-1}}$; store transitions
  \For{$e=1,\dots,E$}
    \ForAll{participants $i$ \textbf{in parallel}}
      \State $g_{i,d}\gets\nabla\ell_{i,d}$ for each own day $d\in\mathcal B_k$
      \State $\bar g_{i,d}\gets g_{i,d}/\max(1,\|g_{i,d}\|/C)$
      \State $\tilde g_i\gets\sum_d\bar g_{i,d}+\mathcal N(0,\sigma^2C^2I/N)$
    \EndFor
    \State Aggregator: $\tilde g\gets\textsc{SecAgg}(\{\tilde g_i\})$; Adam step on $(\theta,\phi)$
  \EndFor
\EndFor
\end{algorithmic}
\end{algorithm}

\subsection{Privacy Guarantee}
\begin{proposition}\label{prop:dp}
For every household $i$, the sequence of securely aggregated updates over $K$ rounds, and every function of it, is $(\varepsilon,\delta)$-differentially private with respect to adding or removing one day of household $i$, conditional on the public market results. Here $\varepsilon=\varepsilon_{\mathrm{RDP}}(q,z,K,\delta)$ is the R\'enyi-DP bound of the sampled Gaussian mechanism with multiplier $z=\sigma/\sqrt{E+1}$. If a coalition holds a fraction $\kappa$ of the noise shares, the guarantee holds with $z\sqrt{1-\kappa}$ in place of $z$.
\end{proposition}

\textit{Proof sketch:} Adding or removing one day changes the sum of clipped per-day gradients by at most $C$ in $\ell_2$ norm, so each epoch is a Gaussian mechanism with multiplier $\sigma$. Inputs from other households depend on the target household only through public market results. The accountant also budgets a fairness release with multiplier $\sqrt2\sigma$ and sensitivity $\sqrt2$. With the Kolm--Pollak reward this release never takes place, so the stated $\varepsilon$ is conservative. Rényi DP of Gaussian mechanisms adds up, which gives one mechanism per round with multiplier $\sigma/\sqrt{E+1}$. Poisson sampling and composition over $K$ rounds follow the sampled Gaussian accountant \cite{mironov2019sgm,abadi2016dpsgd}, and the conversion to $(\varepsilon,\delta)$ uses \cite[Prop.~3]{mironov2017rdp}. Colluders can remove their own noise shares, which leaves a variance of $(1-\kappa)\sigma^2C^2$. Post-processing then covers Adam, the broadcast models and the deployed policy. \hfill$\square$

\begin{figure}[!t]
\centering
\includegraphics[width=\columnwidth]{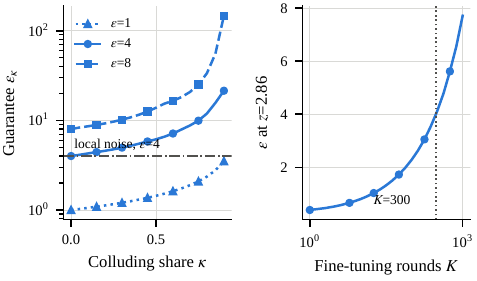}
\caption{Privacy guarantee of DPF-MAPPO ($\delta=10^{-4}$, $q=48/365$). Left: guarantee against the share $\kappa$ of colluding noise shares for distributed noise calibrated to $\varepsilon\in\{1,4,8\}$, and for local noise at $\varepsilon=4$ ($K=300$). Right: $\varepsilon$ against the number of rounds at the noise level used for $\varepsilon=4$.}
\label{fig:collusion}
\end{figure}

For $\varepsilon=4$, $\delta=10^{-4}$, $q=0.1315$, $K=300$ and $E=2$, the per-round multiplier is $z=2.86$. Fig.~\ref{fig:collusion} shows how the guarantee depends on collusion and on training length. With distributed noise, $\varepsilon_\kappa$ grows slowly at first: 4.28, 4.75 and 6.15 for $\kappa=0.1$, 0.25 and 0.5. It then rises steeply, to 9.9 at $\kappa=0.75$ and 21.4 at $\kappa=0.9$, because the remaining noise shrinks with $\sqrt{1-\kappa}$. A local-noise variant, in which every household adds the full $\sigma C$, keeps $\varepsilon=4$ under any collusion at a $\sqrt N$ larger total noise. The operator can therefore choose distributed noise when most peers are trusted not to pool their shares, and local noise otherwise. For a fixed noise level, $\varepsilon$ grows sublinearly with the number of rounds, from 2.3 at $K=100$ to 7.7 at $K=1{,}000$. This growth sets the budget for any later retraining.

\section{Case Study}\label{sec:setup}

\subsection{Data and Parameters}
Household load and PV come from the Ausgrid Solar Home dataset \cite{ratnam2017ausgrid}. After cleaning, 235 of the 300 customers were kept. The 110 feeder households and the 110 public households were drawn from them without overlap. PV is rescaled to 6.6~kWp per PV household. The financial years 2010--11, 2011--12 and 2012--13 serve as the training, validation and test years, so no test day is seen in training or tuning. Import prices follow the 2026--27 Default Market Offer time-of-use cap for the Ausgrid zone \cite{aer2026dmo}: 60.20~c/kWh from 3:00 to 9:00~p.m. in November--March and June--August, and 24.04~c/kWh at other times, with a supply charge of 176.41~c/day. The export tariff is 4.95~c/kWh, the midpoint of the 2026--27 benchmark range \cite{ipart2026fit}. Under these settings, the average participant pays \$1,900 per year without P2P trading.

\subsection{Comparison Methods}
DPF-MAPPO is compared with the following: no trading; rule-based P2P under the $k$-double auction and under MMR, where each household bids its full surplus or deficit at the mid price; independent PPO (IPPO) with separate networks; and MAPPO with a critic that sees the global state. MAPPO and IPPO were trained for 1,800 rounds of 16 days, the same number of rounds as DPF-MAPPO's pretraining and fine-tuning together. Ablations remove the fairness term ($\lambda_F=0$) or the privacy noise ($\varepsilon=\infty$, same anchor). A daily linear programme with perfect foresight and free pooling gives a lower bound on community cost. All learning methods use the same network sizes.

\subsection{Metrics and Statistics}
The main metric is the mean annual bill saving against no trading on the test year. Fairness is measured by Jain's index of the annual savings in dollars, with negatives set to zero. Individual rationality (IR) is violated when a household's annual bill is higher than without trading. The main comparison uses 10 seeds, and the other blocks use 5. Paired Wilcoxon signed-rank tests compare DPF-MAPPO with each alternative, paired by seed, and a second test pairs the 20 households after averaging over seeds.

Membership inference is tested with a white-box attacker that holds the final actor and critic. For each household-day, the attack scores the critic's squared error on the realised return (a lower error suggests a member) and the KL divergence of the actor from the pretrained policy (a higher divergence suggests a member). Members are 120 random training-year days and non-members 120 random test-year days. 
Interannual variations in weather conditions lead to deviations 
from an AUC of 0.5, even for models trained without access to 
feeder data.
The pretrained model is therefore used as a reference, and the excess AUC over it is reported. As a positive control, models were also fine-tuned on only eight days for 300 rounds, with and without noise.

\section{Results and Discussion}\label{sec:results}

\subsection{Main Comparison}
\begin{figure}[!t]
\centering
\includegraphics[width=\columnwidth]{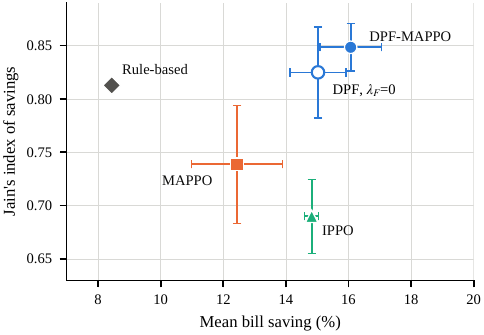}
\caption{Mean bill saving and Jain's index of savings on the test year ($N=20$). Bars show one standard deviation over seeds (10 for the learning methods).}
\label{fig:main}
\end{figure}

Table~\ref{tab:main} and Fig.~\ref{fig:main} present the 
comparative performance of the considered methods for $N=20$ 
participating households.
DPF-MAPPO at $\varepsilon=4$ reduced the mean bill by $16.1\pm1.0\%$, i.e. from \$1,900 to about \$1,595 per year. MAPPO reached $12.4\pm1.5\%$ and IPPO $14.8\pm0.2\%$. The rule-based market saved 8.4\%, with identical results under the $k$-double auction and MMR. 
The identical performance follows from midpoint bidding by all 
households, under which the uniform clearing price coincides 
with the MMR price.
The perfect-foresight linear programme cut community cost by 35.1\%, which shows how much a fully coordinated community with free pooling could save.

\input{tables/tab_main}

Fairness followed a different order. DPF-MAPPO had the highest Jain's index (0.848), followed by the rule-based market (0.813), MAPPO (0.739) and IPPO (0.690). IPPO traded the most energy, 31~MWh, but its gains were concentrated, and 4.5\% of households paid more than without trading. In contrast, no household was worse off under DPF-MAPPO in any of the 10 seeds. As can be seen from Table~\ref{tab:tests}, DPF-MAPPO saved more than MAPPO ($p=0.002$) and IPPO ($p=0.020$), and its Jain's index was higher than both ($p\le0.004$). At household level, all 20 households saved more with DPF-MAPPO than with MAPPO.

\input{tables/tab_tests}

\begin{figure}[!t]
\centering
\includegraphics[width=\columnwidth]{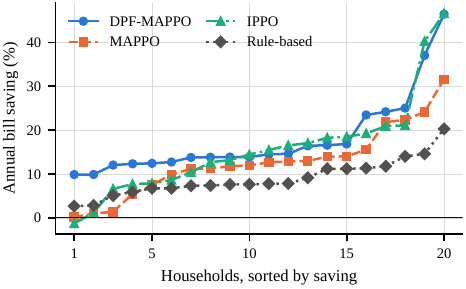}
\caption{Annual bill saving of each of the 20 participants, averaged over seeds and sorted (test year).}
\label{fig:spread}
\end{figure}

Fig.~\ref{fig:spread} shows the saving of each household, averaged over seeds and sorted. Under DPF-MAPPO, the household with the lowest saving still saved 9.9\%, and the median was 14.2\%. The three households with the lowest saving under MAPPO and IPPO saved between $-1.3\%$ and 6.6\%. Their median savings (12.3\% and 15.0\%) were close to that of DPF-MAPPO. The gain in Jain's index therefore comes mainly from the lower tail. The top saver, a household with PV and a battery, saved 46.5\% under DPF-MAPPO and 46.6\% under IPPO, so the higher fairness was not obtained by holding back the households that save most.

The fairness term increased the saving by 1.0 percentage point ($p=0.020$), and 19 of the 20 households gained from it. Its effect on Jain's index (0.848 against 0.825) was not significant ($p=0.28$). The Kolm--Pollak term therefore raised savings without reducing fairness. It did not measurably increase fairness on its own.

\subsection{Daily Operation}
\begin{figure*}[!t]
\centering
\includegraphics[width=\textwidth]{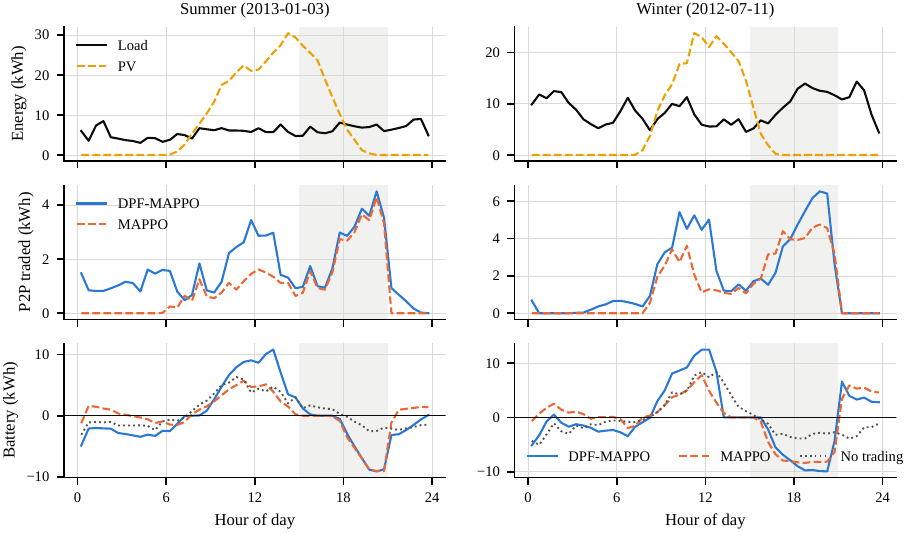}
\caption{Operation of the 20 participants on a summer and a winter test day (seed-0 policies). Top: total load and available PV. Middle: energy traded P2P per half hour. Bottom: total battery power (charge positive). Shaded: peak tariff window, 3--9~p.m.}
\label{fig:daily}
\end{figure*}

Fig.~\ref{fig:daily} shows how the seed-0 policies operated the community on a summer day (3 January 2013) and a winter day (11 July 2012) of the test year. Each day is the median-PV day of its month. On the summer day, DPF-MAPPO traded 78~kWh between participants against 45~kWh under MAPPO, and grid imports fell from 126 to 77~kWh. The energy cost of the 20 participants, without fixed supply charges, was \$8.60 under DPF-MAPPO, \$19.26 under MAPPO and \$31.17 without trading. The main difference lies in the use of batteries. DPF-MAPPO charged harder from midday PV, up to about 11~kWh per interval for the community, and discharged through the evening peak. It also traded 0.8--1.6~kWh per interval overnight. With no PV at night, this energy can only come from battery households supplying their neighbours. MAPPO did not trade before 6~a.m.

On the winter day, PV covered the load only around midday, and half or more of all trades took place in the evening peak under both policies. DPF-MAPPO traded 94~kWh against 68~kWh, and the energy cost was \$71.76 against \$79.15 (\$91.10 without trading). The rule-based battery charged and discharged more gently, because it only follows the household's own surplus.

\subsection{Scalability and Network Feasibility}

\begin{figure}[!t]
\centering
\includegraphics[width=\columnwidth]{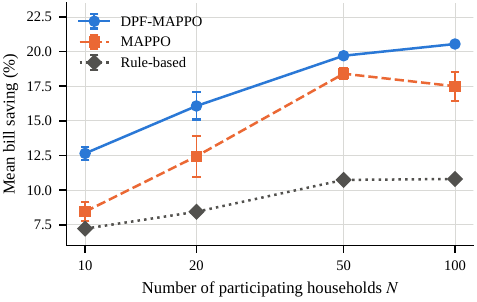}
\caption{Mean bill saving against the number of participants (test year).}
\label{fig:scale}
\end{figure}

Fig.~\ref{fig:scale} and Table~\ref{tab:scal} present the 
performance of the trading strategies under varying levels of 
market participation. The mean electricity cost savings achieved 
by DPF-MAPPO increased from 12.6\% at $N=10$ to 19.7\% at 
$N=50$ and 20.5\% at $N=100$, reflecting greater opportunities 
for local utilisation of surplus PV generation. MAPPO achieved 
consistently lower savings, with a decline from 18.4\% to 
17.5\% as $N$ increased from 50 to 100. DPF-MAPPO maintained 
individual economic benefits across all participation levels, 
with no household incurring higher electricity costs relative 
to the retailer-only baseline. Three-phase AC power flow 
analysis revealed no voltage limit violations throughout the 
28-day test period, with a maximum nodal voltage of 1.047~pu. 
These results demonstrate the ability of DPF-MAPPO to 
accommodate increasing market participation while maintaining 
individual economic benefits and voltage feasibility.

\input{tables/tab_scalability}


\subsection{Privacy and Utility}

\begin{figure}[!t]
\centering
\includegraphics[width=\columnwidth]{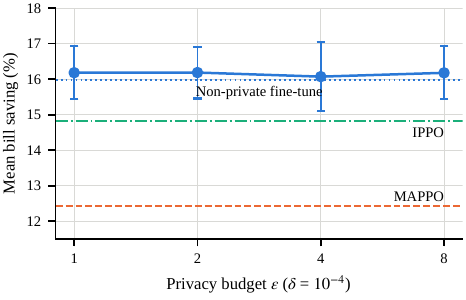}
\caption{Mean bill saving against the privacy budget ($N=20$). Horizontal lines show the non-private fine-tune and the baselines.}
\label{fig:eps}
\end{figure}

Table~\ref{tab:privacy} and Fig.~\ref{fig:eps} indicate limited 
sensitivity of economic performance to the privacy budget. 
Mean electricity cost savings remained between 16.1\% and 16.2\% 
across $\varepsilon\in[1,8]$ and under local noise perturbation, 
with noise multipliers ranging from 1.68 to 10.16. The non-private 
ablation with identical KL regularisation achieved savings of 
16.0\%. DPF-MAPPO consistently outperformed the non-private 
ablation across all 10 random seeds, with a mean improvement 
of 0.08 percentage points ($p=0.002$). Despite its statistical 
significance, the improvement is of negligible practical 
magnitude. These results indicate that KL-regularised fine-tuning 
preserves the performance of the pretrained policy across the 
investigated privacy budgets. The economic benefits are primarily 
attributable to public pretraining, with private fine-tuning 
maintaining comparable performance across all tested privacy 
levels.

\input{tables/tab_privacy}

\begin{figure}[!t]
\centering
\includegraphics[width=\columnwidth]{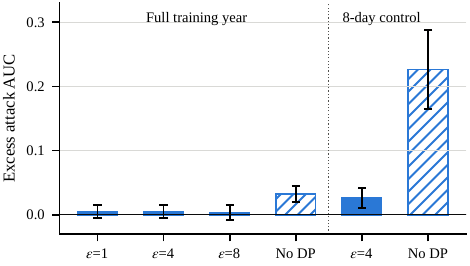}
\caption{Excess AUC of the critic-based membership attack over the pretrained reference (5 seeds). Left: models fine-tuned on the full training year. Right: positive control fine-tuned on eight days. Hatched bars: no DP.}
\label{fig:mia}
\end{figure}

The membership-inference results are shown in Fig.~\ref{fig:mia}. On the trained models, the excess AUC of the critic-based attack was $0.005\pm0.010$ at $\varepsilon=4$, against $0.033\pm0.013$ for the non-private fine-tune. The positive control confirms that the attack can detect memorisation. A non-private model fine-tuned on eight days gave an excess AUC of $0.226\pm0.061$, which fell to $0.026\pm0.016$ with noise at $\varepsilon=4$. A full year of data and a small network leave little to memorise, even without noise. The DP guarantee bounds this leakage formally, whatever the attack.

\subsection{Effect of Private Fine-Tuning}\label{sec:finetune}
\begin{figure}[!t]
\centering
\includegraphics[width=\columnwidth]{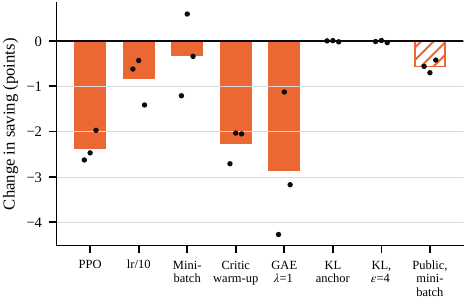}
\caption{Change in saving on the first 120 validation days after 100 fine-tuning rounds, relative to the warm start of the same seed ($N=20$; dots: seeds 0--2; no noise unless stated). Orange: unanchored variants. Blue: KL anchor. Hatched: continued training on the public households.}
\label{fig:finetune}
\end{figure}

Fig.~\ref{fig:finetune} reports the fine-tuning study on the validation year. Each variant ran 100 rounds from the warm start of the same seed, and the change in saving is paired by seed. Without the anchor and without noise, the fine-tuning recipe of Algorithm~\ref{alg:dpf} lowered the saving by 2.4 points (from 11.5\% to 9.2\%) in all three seeds. A learning rate ten times smaller reduced the loss to 0.8 points. Standard minibatch PPO, i.e. the pretraining recipe, lost 0.3 points on the feeder households and 0.6 points when it continued on the public households. A critic warm-up of 50 rounds and Monte-Carlo advantages ($\lambda_{\mathrm{GAE}}=1$) made the loss larger, so an inaccurate critic is not the cause. With the KL anchor, the saving stayed within 0.04 points of the warm start, with and without noise.

These results show that further policy-gradient training from a good warm start drifts away from it under every unanchored recipe tested. The drift is larger for full-batch updates with per-day advantage normalisation, which the privacy accounting requires. The anchor keeps the policy at the warm start. In this setting, private fine-tuning therefore protects the warm-start utility but does not add to it. The deployed policy is still covered by the guarantee, because it is computed from the noised updates.

\subsection{Sensitivity and Robustness}
\begin{figure}[!t]
\centering
\includegraphics[width=\columnwidth]{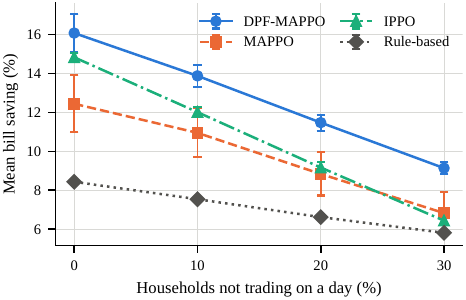}
\caption{Mean bill saving when a share of participants does not trade, without retraining ($N=20$).}
\label{fig:drop}
\end{figure}

Table~\ref{tab:sens} and Fig.~\ref{fig:drop} summarise the sensitivity cases. A P2P network fee reduced the saving of DPF-MAPPO to 12.8\% at 5~c/kWh and 9.4\% at 10~c/kWh. At 10~c/kWh, 5\% of households were worse off. MAPPO was more sensitive, with 4.1\% saving and 23\% of households worse off at 10~c/kWh. Larger PV systems of 10~kWp raised the saving to 18.2\%. A PV forecast error of up to 30\% had no measurable effect (16.1\%). Participant dropout had a larger effect. When 30\% of participants did not trade on a given day, the saving of DPF-MAPPO fell to 9.1\% and 18\% of households were worse off. This result indicates that the trained policies depend on enough active traders. Retraining with simulated dropout would be a natural remedy.

\input{tables/tab_sensitivity}

\subsection{Outcomes by Household Type}
\begin{figure}[!t]
\centering
\includegraphics[width=\columnwidth]{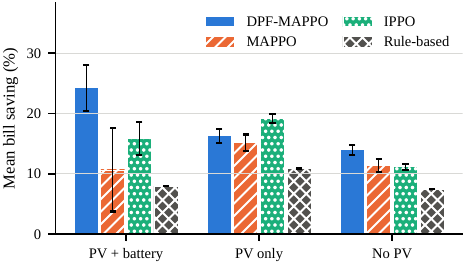}
\caption{Mean bill saving by household type ($N=20$, test year).}
\label{fig:types}
\end{figure}

Fig.~\ref{fig:types} breaks the savings down by type. Under DPF-MAPPO, households with PV and a battery saved the most (24.3\%). Households without PV saved 14.0\%, against 11.4\% under MAPPO and 11.2\% under IPPO, and their effective import price fell from 32.1 to 25.7~c/kWh. IPPO gave the PV-only households the highest saving (19.1\%). Its households with batteries, however, saved only 15.8\%, which explains part of its lower Jain's index.

\subsection{Limitations}

The privacy guarantee is restricted to the policy training 
mechanism and does not extend to market orders disclosed to 
the operator. Hyperparameter selection using validation data 
is excluded from the reported privacy accounting. Empirical 
privacy evaluation is limited to membership inference, with 
gradient reconstruction left for future investigation. 

The pretraining and participant populations originate from 
the same dataset and geographical region, limiting conclusions 
regarding cross-regional generalisability. The network and 
economic assessments are subject to the adopted historical 
demand profiles, tariff assumptions, unity power factor, 
and curtailment-based voltage management.

Although KL-regularised private fine-tuning preserves the 
economic performance of the publicly pretrained policy, it 
does not yield additional economic benefits under the 
investigated conditions. Further investigation is required 
to characterise the underlying training instability and 
evaluate policy transferability across heterogeneous 
community energy systems.

%

\section{Conclusion}\label{sec:conclusion}

This study proposed DPF-MAPPO for privacy-preserving and 
fair P2P energy trading in community microgrids. The proposed 
framework integrates public pretraining, differentially private 
fine-tuning with secure aggregation, a Kolm--Pollak fairness 
objective, and KL regularisation, providing a formal 
$(\varepsilon,\delta)$-DP guarantee at the household-day level 
for the accounted training mechanism. Evaluation using Ausgrid 
data and two IEEE European LV test feeders demonstrated that 
DPF-MAPPO achieved mean electricity cost savings of 16.1\% 
at $\varepsilon=4$ for 20 participating households, compared 
with 12.4\% and 14.8\% for MAPPO and IPPO, respectively. 
The proposed method achieved a Jain's fairness index of 0.848, 
with no participating household incurring higher electricity 
costs relative to the retailer-only baseline. Economic performance 
remained largely insensitive to the privacy budget over the 
investigated range of $\varepsilon=1$ to 8, while membership 
inference experiments indicated limited additional leakage 
relative to the pretrained policy. Under distributed noise 
perturbation, the privacy bound remained below $\varepsilon=6.2$ 
with up to 50\% of the other households colluding. Mean cost 
savings increased to 20.5\% with 100 participants, without 
voltage limit violations. The theoretical analysis further 
established that Jain-index-based reward formulation can 
incentivise levelling down, whereas the Kolm--Pollak formulation 
precludes such behaviour.

The findings demonstrate the potential of learning-based P2P 
energy trading to reconcile data privacy, economic fairness, 
and voltage feasibility while preserving economic performance. 
The effectiveness of the proposed framework remains contingent 
on the availability of representative public pretraining data. 
Future research will focus on improving private policy 
adaptation and training stability, ensuring robustness to 
participant dropout, extending privacy protection to market 
clearing and hyperparameter selection, and evaluating policy 
transferability across heterogeneous community energy systems.


\section*{Acknowledgment}
The authors acknowledge University of New South
Wales (UNSW) for providing the financial supports to
perform this research.

\bibliographystyle{IEEEtran}
\bibliography{references}

\end{document}

%% file: tables/tab_main.tex
\begin{table*}[!t]
\caption{Main comparison on the test year ($N=20$; mean $\pm$ s.d. over 10 seeds)}
\label{tab:main}
\centering
\footnotesize
\setlength{\tabcolsep}{4pt}
\begin{tabular}{lccccc}
\toprule
Method & Saving (\%) & Jain & IR viol. (\%) & P2P (MWh) & Self-suff. (\%) \\
\midrule
No trading & 0.0 & 1.000 & 0.0 & 0.0 & 39.8 \\
Rule-based ($k$-DA) & 8.4 & 0.813 & 0.0 & 12.1 & 48.5 \\
Rule-based (MMR) & 8.4 & 0.813 & 0.0 & 12.1 & 48.5 \\
IPPO & 14.8 $\pm$ 0.2 & 0.690 $\pm$ 0.035 & 4.5 & 30.9 & 50.8 \\
MAPPO & 12.4 $\pm$ 1.5 & 0.739 $\pm$ 0.055 & 6.0 & 20.4 & 41.8 \\
\midrule
DPF-MAPPO ($\varepsilon=4$) & 16.1 $\pm$ 1.0 & 0.848 $\pm$ 0.022 & 0.0 & 25.1 & 47.0 \\
\quad w/o fairness term & 15.0 $\pm$ 0.9 & 0.825 $\pm$ 0.043 & 0.0 & 23.8 & 47.7 \\
\quad w/o privacy & 16.0 $\pm$ 1.0 & 0.846 $\pm$ 0.024 & 0.0 & 25.0 & 46.8 \\
\midrule
LP benchmark$^{\dagger}$ & 35.1 & -- & -- & 53.3 & -- \\
\bottomrule
\end{tabular}
\\[2pt] \parbox{\textwidth}{\scriptsize $^{\dagger}$Community-level cost reduction with perfect foresight and free pooling; a lower bound on cost, not a market outcome. IR viol.: share of households with a higher bill than without trading.}
\end{table*}

%% file: tables/tab_tests.tex
\begin{table}[!t]
\caption{Paired Wilcoxon signed-rank tests, DPF-MAPPO ($\varepsilon=4$) against each alternative (10 seeds)}
\label{tab:tests}
\centering
\scriptsize
\setlength{\tabcolsep}{2.5pt}
\begin{tabular}{lcccccc}
\toprule
Alternative & $\Delta$ saving & $p$ & $\Delta$ Jain & $p$ & HH better & $p$ (HH) \\
\midrule
MAPPO & +3.63 & 0.002 & +0.110 & 0.004 & 20/20 & $<$0.001 \\
IPPO & +1.25 & 0.020 & +0.159 & 0.002 & 11/20 & 0.368 \\
w/o fairness term & +1.04 & 0.020 & +0.024 & 0.275 & 19/20 & $<$0.001 \\
w/o privacy & +0.08 & 0.002 & +0.003 & 0.002 & 15/20 & 0.044 \\
\bottomrule
\end{tabular}
\\[2pt] \parbox{\columnwidth}{\scriptsize Seed-level tests pair runs by seed. HH: per-household annual saving averaged over seeds, paired over the 20 households.}
\end{table}

%% file: tables/tab_scalability.tex
\begin{table*}[!t]
\caption{Scalability and network check on the two-feeder LV network}
\label{tab:scal}
\centering
\footnotesize
\setlength{\tabcolsep}{4pt}
\begin{tabular}{lccccccc}
\toprule
$N$ & Rule & MAPPO & DPF & Jain (DPF) & IR viol. (\%) & V viol. & $V_{\max}$ (pu) \\
\midrule
10 & 7.2 & 8.4 $\pm$ 0.7 & 12.6 $\pm$ 0.5 & 0.900 $\pm$ 0.041 & 0.0 & 0/0 & 1.047 \\
20 & 8.4 & 12.4 $\pm$ 1.5 & 16.1 $\pm$ 1.0 & 0.848 $\pm$ 0.022 & 0.0 & 0/0 & 1.047 \\
50 & 10.7 & 18.4 $\pm$ 0.4 & 19.7 $\pm$ 0.2 & 0.817 $\pm$ 0.016 & 0.0 & 0/0 & 1.047 \\
100 & 10.8 & 17.5 $\pm$ 1.0 & 20.5 $\pm$ 0.2 & 0.859 $\pm$ 0.004 & 0.0 & 0/0 & 1.047 \\
\bottomrule
\end{tabular}
\\[2pt] \parbox{\textwidth}{\scriptsize Saving in \%. V viol.: over-/under-voltage intervals in the three-phase AC check on 28 stratified test days (DPF, mean over seeds).}
\end{table*}

%% file: tables/tab_privacy.tex
\begin{table}[!t]
\caption{Privacy--utility trade-off ($N=20$, $\delta=10^{-4}$)}
\label{tab:privacy}
\centering
\scriptsize
\setlength{\tabcolsep}{2.5pt}
\begin{tabular}{lccccc}
\toprule
Setting & $z$ & Saving (\%) & Jain & Exc. AUC & $\varepsilon_{0.5}$ \\
\midrule
$\varepsilon=1$ & 10.16 & 16.2 $\pm$ 0.7 & 0.832 & +0.005 $\pm$ 0.010 & 1.44 \\
$\varepsilon=2$ & 5.29 & 16.2 $\pm$ 0.7 & 0.835 & -- & 2.94 \\
$\varepsilon=4$ & 2.86 & 16.1 $\pm$ 1.0 & 0.848 & +0.005 $\pm$ 0.010 & 6.15 \\
$\varepsilon=8$ & 1.68 & 16.2 $\pm$ 0.7 & 0.833 & +0.003 $\pm$ 0.012 & 13.82 \\
$\varepsilon=4$, local & 2.86 & 16.2 $\pm$ 0.7 & 0.834 & -- & -- \\
No DP & -- & 16.0 $\pm$ 1.0 & 0.846 & +0.033 $\pm$ 0.013 & -- \\
\bottomrule
\end{tabular}
\\[2pt] \parbox{\columnwidth}{\scriptsize Mean $\pm$ s.d. over seeds; Jain: mean. $z$: per-round noise multiplier. Excess AUC: membership-inference AUC above the public warm-start reference. $\varepsilon_{0.5}$: guarantee when half of the other households collude. Seeds: 10 for $\varepsilon=4$ and no DP, 5 otherwise; attacks on seeds 0--4.}
\end{table}

%% file: tables/tab_sensitivity.tex
\begin{table}[!t]
\caption{Sensitivity and robustness ($N=20$)}
\label{tab:sens}
\centering
\scriptsize
\setlength{\tabcolsep}{2.5pt}
\begin{tabular}{lcccc}
\toprule
Case & DPF (\%) & IR (\%) & MAPPO (\%) & IR (\%) \\
\midrule
Base case & 16.1 $\pm$ 1.0 & 0.0 & 12.4 $\pm$ 1.5 & 6.0 \\
Network fee 5 c/kWh & 12.8 $\pm$ 0.6 & 0.0 & 6.6 $\pm$ 1.8 & 23.3 \\
Network fee 10 c/kWh & 9.4 $\pm$ 0.4 & 5.0 & 4.1 $\pm$ 1.5 & 23.3 \\
PV 10 kWp & 18.2 $\pm$ 1.6 & 0.0 & 17.7 $\pm$ 0.5 & 0.0 \\
\midrule
PV forecast error 30\% & 16.1 $\pm$ 0.7 & 0.0 & 12.9 $\pm$ 1.4 & 5.0 \\
Dropout 10\% & 13.9 $\pm$ 0.6 & 0.0 & 10.9 $\pm$ 1.3 & 8.0 \\
Dropout 30\% & 9.1 $\pm$ 0.3 & 18.0 & 6.8 $\pm$ 1.1 & 21.0 \\
\bottomrule
\end{tabular}
\\[2pt] \parbox{\columnwidth}{\scriptsize Saving and share of households worse off (IR). Fee and PV cases retrain the policies (3 seeds); forecast-error and dropout cases evaluate the base-case policies without retraining.}
\end{table}

%% file: references.bib
@article{ye2021scalable,
  author = {Ye, Yujian and Tang, Yi and Wang, Huiyu and Zhang, Xiao-Ping and Strbac, Goran},
  title = {{A Scalable Privacy-Preserving Multi-Agent Deep Reinforcement Learning Approach for Large-Scale Peer-to-Peer Transactive Energy Trading}},
  year = {2021},
  doi = {10.1109/tsg.2021.3103917},
  volume = {12},
  number = {6},
  pages = {5185--5200},
  publisher = {Institute of Electrical and Electronics Engineers (IEEE)},
  journal = {IEEE Transactions on Smart Grid}
}

@inproceedings{qiu2021ijcai,
  author = {Qiu, Dawei and Wang, Jianhong and Wang, Junkai and Strbac, Goran},
  title = {{Multi-Agent Reinforcement Learning for Automated Peer-to-Peer Energy Trading in Double-Side Auction Market}},
  year = {2021},
  doi = {10.24963/ijcai.2021/401},
  pages = {2913--2920},
  publisher = {International Joint Conferences on Artificial Intelligence Organization},
  booktitle = {Proceedings of the Thirtieth International Joint Conference on Artificial Intelligence}
}

@article{samende2022maddpg,
  author = {Samende, Cephas and Cao, Jun and Fan, Zhong},
  title = {{Multi-agent deep deterministic policy gradient algorithm for peer-to-peer energy trading considering distribution network constraints}},
  year = {2022},
  doi = {10.1016/j.apenergy.2022.119123},
  volume = {317},
  pages = {119123},
  publisher = {Elsevier BV},
  journal = {Applied Energy}
}

@article{zhao2023auction,
  author = {Zhao, Zibo and Feng, Chen and Liu, Andrew L.},
  title = {{Comparisons of Auction Designs Through Multiagent Learning in Peer-to-Peer Energy Trading}},
  year = {2023},
  doi = {10.1109/tsg.2022.3190814},
  volume = {14},
  number = {1},
  pages = {593--605},
  publisher = {Institute of Electrical and Electronics Engineers (IEEE)},
  journal = {IEEE Transactions on Smart Grid}
}

@article{qiu2023meanfield,
  author = {Qiu, Dawei and Wang, Jianhong and Dong, Zihang and Wang, Yi and Strbac, Goran},
  title = {{Mean-Field Multi-Agent Reinforcement Learning for Peer-to-Peer Multi-Energy Trading}},
  year = {2023},
  doi = {10.1109/tpwrs.2022.3217922},
  volume = {38},
  number = {5},
  pages = {4853--4866},
  publisher = {Institute of Electrical and Electronics Engineers (IEEE)},
  journal = {IEEE Transactions on Power Systems}
}

@article{liu2025carbon,
  author = {Liu, Xiao and Ye, Yujian and Li, Sinan and Zhang, Cuo and Ma, Qianyi and Zhu, Jianguo},
  title = {{Carbon-Aware Peer-to-Peer Energy Trading in an Unbalanced Distribution Network via a Nash Equilibrium Discovery Deep Reinforcement Learning Approach}},
  year = {2025},
  doi = {10.1109/tsg.2025.3561515},
  volume = {16},
  number = {4},
  pages = {3392--3407},
  publisher = {Institute of Electrical and Electronics Engineers (IEEE)},
  journal = {IEEE Transactions on Smart Grid}
}

@article{ye2025frl,
  author = {Ye, Zhian and Qiu, Dawei and Li, Shuangqi and Fan, Zhong and Strbac, Goran},
  title = {{Federated Reinforcement Learning for decentralized peer-to-peer energy trading}},
  year = {2025},
  doi = {10.1016/j.egyai.2025.100500},
  volume = {20},
  pages = {100500},
  publisher = {Elsevier BV},
  journal = {Energy and AI}
}

@article{liu2025beafl,
  author = {Liu, Ziming and Huang, Bonan and Li, Yushuai and Zhang, Cheng and Li, Tianyi and Sun, Qiuye and Gao, David Wenzhong},
  title = {{Blockchain and Federated Learning in P2P Energy Trading: Privacy Protection and Prosumer Incentives}},
  year = {2025},
  doi = {10.1109/tii.2025.3598484},
  volume = {21},
  number = {12},
  pages = {9446--9457},
  publisher = {Institute of Electrical and Electronics Engineers (IEEE)},
  journal = {IEEE Transactions on Industrial Informatics}
}

@article{liu2024hybrid,
  author = {Liu, Junhong and Long, Qinfei and Liu, Rong-Peng and Liu, Wenjie and Cui, Xin and Hou, Yunhe},
  title = {{Privacy-Preserving Peer-to-Peer Energy Trading via Hybrid Secure Computations}},
  year = {2024},
  doi = {10.1109/tsg.2023.3293549},
  volume = {15},
  number = {2},
  pages = {1951--1964},
  publisher = {Institute of Electrical and Electronics Engineers (IEEE)},
  journal = {IEEE Transactions on Smart Grid}
}

@article{cao2026dp,
  author = {Cao, Yuji and Chen, Yue},
  title = {{A Differentially Private Energy Trading Mechanism Approaching Social Optimum}},
  year = {2026},
  doi = {10.1109/tsg.2025.3628290},
  volume = {17},
  number = {2},
  pages = {1444--1456},
  publisher = {Institute of Electrical and Electronics Engineers (IEEE)},
  journal = {IEEE Transactions on Smart Grid}
}

@article{ahmed2024dp,
  author = {Ahmed, Syed Adrees and Huang, Qi and Zhang, Zhenyuan and Li, Jian and Amin, Waqas and Afzal, Muhammad and Hussain, Jawad and Hussain, Fazal},
  title = {{Optimization of social welfare and mitigating privacy risks in P2P energy trading: Differential privacy for secure data reporting}},
  year = {2024},
  doi = {10.1016/j.apenergy.2023.122403},
  volume = {356},
  pages = {122403},
  publisher = {Elsevier BV},
  journal = {Applied Energy}
}

@article{moret2019collectives,
  author = {Moret, Fabio and Pinson, Pierre},
  title = {{Energy Collectives: A Community and Fairness Based Approach to Future Electricity Markets}},
  year = {2019},
  doi = {10.1109/tpwrs.2018.2808961},
  volume = {34},
  number = {5},
  pages = {3994--4004},
  publisher = {Institute of Electrical and Electronics Engineers (IEEE)},
  journal = {IEEE Transactions on Power Systems}
}

@article{zhong2021nash,
  author = {Zhong, Weifeng and Xie, Shengli and Xie, Kan and Yang, Qiyu and Xie, Lihua},
  title = {{Cooperative P2P Energy Trading in Active Distribution Networks: An MILP-Based Nash Bargaining Solution}},
  year = {2020},
  doi = {10.1109/tsg.2020.3031013},
  pages = {1--1},
  publisher = {Institute of Electrical and Electronics Engineers (IEEE)},
  journal = {IEEE Transactions on Smart Grid}
}

@article{zare2024fair,
  author = {Zare, Amir and Mehdinejad, Mehdi and Abedi, Mehrdad},
  title = {{Designing a decentralized peer-to-peer energy market for an active distribution network considering loss and transaction fee allocation, and fairness}},
  year = {2024},
  doi = {10.1016/j.apenergy.2023.122527},
  volume = {358},
  pages = {122527},
  publisher = {Elsevier BV},
  journal = {Applied Energy}
}

@article{dynge2025justice,
  author = {Dynge, Marthe Fogstad and Cali, Umit},
  title = {{Distributive energy justice in local electricity markets: Assessing the performance of fairness indicators}},
  year = {2025},
  doi = {10.1016/j.apenergy.2025.125463},
  volume = {384},
  pages = {125463},
  publisher = {Elsevier BV},
  journal = {Applied Energy}
}

@article{jadhav2026fairmarket,
  author = {Jadhav, Shrenik and Sevak, Birva and Das, Srijita and Hussain, Akhtar and Su, Wencong and Bui, Van-Hai},
  title = {{Scalable fairness shaping with LLM-guided multi-agent reinforcement learning for peer-to-peer electricity markets}},
  year = {2026},
  doi = {10.1016/j.jup.2026.102168},
  volume = {100},
  pages = {102168},
  publisher = {Elsevier BV},
  journal = {Utilities Policy}
}

@article{ma2026equity,
  author = {Ma, Qianyi and Liu, Zifa and Liu, Xiao and Zhu, Ziqing and Bu, Siqi},
  title = {{Equity-Aware Peer-to-Peer Energy Trading Market to Mitigate Energy Poverty: An LLM -- RL Agentic Workflow}},
  year = {2026},
  doi = {10.1109/tempr.2025.3633992},
  volume = {4},
  number = {2},
  pages = {259--273},
  publisher = {Institute of Electrical and Electronics Engineers (IEEE)},
  journal = {IEEE Transactions on Energy Markets, Policy and Regulation}
}

@article{tushar2020overview,
  author = {Tushar, Wayes and Saha, Tapan Kumar and Yuen, Chau and Smith, David and Poor, H. Vincent},
  title = {{Peer-to-Peer Trading in Electricity Networks: An Overview}},
  year = {2020},
  doi = {10.1109/tsg.2020.2969657},
  volume = {11},
  number = {4},
  pages = {3185--3200},
  publisher = {Institute of Electrical and Electronics Engineers (IEEE)},
  journal = {IEEE Transactions on Smart Grid}
}

@inproceedings{abadi2016dpsgd,
  author = {Abadi, Martin and Chu, Andy and Goodfellow, Ian and McMahan, H. Brendan and Mironov, Ilya and Talwar, Kunal and Zhang, Li},
  title = {{Deep Learning with Differential Privacy}},
  year = {2016},
  doi = {10.1145/2976749.2978318},
  pages = {308--318},
  publisher = {ACM},
  booktitle = {Proceedings of the 2016 ACM SIGSAC Conference on Computer and Communications Security}
}

@inproceedings{mironov2017rdp,
  author = {Mironov, Ilya},
  title = {{Rényi Differential Privacy}},
  year = {2017},
  doi = {10.1109/csf.2017.11},
  pages = {263--275},
  publisher = {IEEE},
  booktitle = {2017 IEEE 30th Computer Security Foundations Symposium (CSF)}
}

@inproceedings{bonawitz2017secagg,
  author = {Bonawitz, Keith and Ivanov, Vladimir and Kreuter, Ben and Marcedone, Antonio and McMahan, H. Brendan and Patel, Sarvar and Ramage, Daniel and Segal, Aaron and Seth, Karn},
  title = {{Practical Secure Aggregation for Privacy-Preserving Machine Learning}},
  year = {2017},
  doi = {10.1145/3133956.3133982},
  pages = {1175--1191},
  publisher = {ACM},
  booktitle = {Proceedings of the 2017 ACM SIGSAC Conference on Computer and Communications Security}
}

@article{thurner2018pandapower,
  author = {Thurner, Leon and Scheidler, Alexander and Schafer, Florian and Menke, Jan-Hendrik and Dollichon, Julian and Meier, Friederike and Meinecke, Steffen and Braun, Martin},
  title = {{Pandapower---An Open-Source Python Tool for Convenient Modeling, Analysis, and Optimization of Electric Power Systems}},
  year = {2018},
  doi = {10.1109/tpwrs.2018.2829021},
  volume = {33},
  number = {6},
  pages = {6510--6521},
  publisher = {Institute of Electrical and Electronics Engineers (IEEE)},
  journal = {IEEE Transactions on Power Systems}
}

@article{ratnam2017ausgrid,
  author = {Ratnam, Elizabeth L. and Weller, Steven R. and Kellett, Christopher M. and Murray, Alan T.},
  title = {{Residential load and rooftop PV generation: an Australian distribution network dataset}},
  year = {2017},
  doi = {10.1080/14786451.2015.1100196},
  volume = {36},
  number = {8},
  pages = {787--806},
  publisher = {Informa UK Limited},
  journal = {International Journal of Sustainable Energy}
}

@inproceedings{yu2022mappo,
  author = {Yu, Chao and Velu, Akash and Vinitsky, Eugene and Gao, Jiaxuan and Wang, Yu and Bayen, Alexandre and Wu, Yi},
  title = {{The Surprising Effectiveness of PPO in Cooperative Multi-Agent Games}},
  booktitle = {Advances in Neural Information Processing Systems (Datasets and Benchmarks Track)},
  volume = {35},
  pages = {24611--24624},
  year = {2022},
  url = {https://neurips.cc/virtual/2022/poster/55717},
  note = {Verified on NeurIPS 2022 page; no DOI issued. Page range taken from a secondary listing; confirm against proceedings.neurips.cc before submission}
}

@inproceedings{long2017mmr,
  author = {Long, Chao and Wu, Jianzhong and Zhang, Chenghua and Thomas, Lee and Cheng, Meng and Jenkins, Nick},
  title = {{Peer-to-peer energy trading in a community microgrid}},
  booktitle = {2017 IEEE Power \& Energy Society General Meeting},
  year = {2017},
  doi = {10.1109/pesgm.2017.8274546}
}

@article{schneider2018feeders,
  author = {Schneider, K. P. and Mather, B. A. and Pal, B. C. and Ten, C.-W. and Shirek, G. J. and Zhu, H. and Fuller, J. C. and Pereira, J. L. R. and Ochoa, L. F. and de Araujo, L. R. and Dugan, R. C. and Matthias, S. and Paudyal, S. and McDermott, T. E. and Kersting, W.},
  title = {{Analytic Considerations and Design Basis for the IEEE Distribution Test Feeders}},
  journal = {IEEE Transactions on Power Systems},
  year = {2018},
  doi = {10.1109/tpwrs.2017.2760011}
}

@inproceedings{zhu2019dlg,
  author = {Zhu, Ligeng and Liu, Zhijian and Han, Song},
  title = {{Deep Leakage from Gradients}},
  booktitle = {Advances in Neural Information Processing Systems},
  volume = {32},
  pages = {14774--14784},
  year = {2019},
  url = {https://papers.nips.cc/paper_files/paper/2019/file/60a6c4002cc7b29142def8871531281a-Paper.pdf},
  note = {Verified on NeurIPS proceedings page; no DOI issued}
}

@misc{mironov2019sgm,
  author = {Mironov, Ilya and Talwar, Kunal and Zhang, Li},
  title = {{R\'enyi Differential Privacy of the Sampled Gaussian Mechanism}},
  year = {2019},
  eprint = {1908.10530},
  archivePrefix = {arXiv},
  doi = {10.48550/arXiv.1908.10530},
  note = {arXiv preprint (not peer reviewed); verified on arxiv.org}
}

@techreport{jain1984fairness,
  author = {Jain, Rajendra K. and Chiu, Dah-Ming W. and Hawe, William R.},
  title = {{A Quantitative Measure of Fairness and Discrimination for Resource Allocation in Shared Computer Systems}},
  institution = {Digital Equipment Corporation},
  number = {DEC-TR-301},
  year = {1984},
  eprint = {cs/9809099},
  archivePrefix = {arXiv},
  note = {Technical report; verified on arxiv.org (cs/9809099)}
}

@article{kolm1976unequal,
  author  = {Kolm, Serge-Christophe},
  title   = {Unequal inequalities. {I}},
  journal = {Journal of Economic Theory},
  volume  = {12},
  number  = {3},
  pages   = {416--442},
  year    = {1976},
  doi     = {10.1016/0022-0531(76)90037-5}
}

@article{mo2000fair,
  author  = {Mo, Jeonghoon and Walrand, Jean},
  title   = {Fair end-to-end window-based congestion control},
  journal = {IEEE/ACM Transactions on Networking},
  volume  = {8},
  number  = {5},
  pages   = {556--567},
  year    = {2000},
  doi     = {10.1109/90.879343}
}

@article{huangfu2018highs,
  author  = {Huangfu, Qi and Hall, J. A. Julian},
  title   = {Parallelizing the dual revised simplex method},
  journal = {Mathematical Programming Computation},
  volume  = {10},
  number  = {1},
  pages   = {119--142},
  year    = {2018},
  doi     = {10.1007/s12532-017-0130-5}
}

@misc{schulman2017ppo,
  author       = {Schulman, John and Wolski, Filip and Dhariwal, Prafulla and Radford, Alec and Klimov, Oleg},
  title        = {Proximal Policy Optimization Algorithms},
  howpublished = {arXiv:1707.06347},
  year         = {2017},
  doi          = {10.48550/arXiv.1707.06347}
}

@techreport{aer2026dmo,
  author      = {{Australian Energy Regulator}},
  title       = {Default market offer prices 2026--27: Final determination},
  institution = {Australian Energy Regulator},
  address     = {Melbourne, Australia},
  month       = may,
  year        = {2026},
  url         = {https://www.aer.gov.au/system/files/2026-05/AER%20-%20Final%20determination%20-%20Default%20market%20offer%202026%E2%80%9327.pdf}
}

@techreport{ipart2026fit,
  author      = {{Independent Pricing and Regulatory Tribunal of NSW}},
  title       = {Solar feed-in tariff benchmark 2026--27: Fact sheet},
  institution = {IPART},
  address     = {Sydney, Australia},
  month       = may,
  year        = {2026},
  url         = {https://www.ipart.nsw.gov.au/sites/default/files/cm9_documents/Fact-Sheet-All-day-solar-feed-in-tariff-benchmark-tariff-2026-27.PDF}
}

@misc{tesla2017powerwall,
  author       = {{Tesla, Inc.}},
  title        = {Powerwall 2 {AC} datasheet},
  howpublished = {Manufacturer datasheet},
  note         = {Accessed Nov. 2026},
  url          = {https://digitalassets.tesla.com/tesla-contents/image/upload/powerwall-2-ac-datasheet-en-na_001}
}
